# Cryogenic Amplification, Sensing, and Frequency Mixing Using a Shunted Superconducting Heater Nanocryotron

Roald Jacobus Hendrik van der Kolk[1*][0009-0009-0423-2611], Mischa Mikhailov[1,3][0000-0001-5645-5192], Jasper van der Boom[1], Behnoosh Babaghorbani[1][0000-0003-0508-0823], Hui Wang[1][0009-0008-8487-7198], Bruno Lopez-Rodriguez[0009-0001-4923-169X], Thomas Scholte[1], Thomas Deschamps[2], Val Zwiller[4,5][0000-0002-5726-1063], Mazhar N. Ali[1][0000-0002-1129-6105] and Iman Esmaeil Zadeh[1][0000-0002-3833-2508]

[1] Delft University of Technology, Delft 2628CJ, Netherlands, Lorentzweg 1
[2] Department of Microtechnology and Nanoscience, Chalmers University of Technology. Kemivagen 9, 412 58 Göteborg, Sweden
[3] B. Verkin Institute for Low Temperature Physics and Engineering of the National Academy of Sciences of Ukraine, 61103, Kharkiv, Ukraine,V47 Nauky Ave.
[4] Rise research institutes of Sweden, 164 40 Kista, Sweden
[5] Quantum Scopes AB, 114 19 Stockholm, Sweden
[*] r.j.h.vanderkolk@tudelft.nl

**Abstract**

Superconducting circuits offer a promising platform for high speed, low power cryogenic signal processing and computation. This study demonstrates a Josephson junction-free superconducting device architecture based on a thermally coupled, resistively shunted nanowire that enables multifunctional cryogenic signal processing. The architecture in this work can be harnessed for amplification, mixing, and sensitive readout of weak signals. We experimentally demonstrate current gain up to 18.4×, tuneable voltage controlled oscillatory (VCO) regimes with gain (K) of 19.93 MHz/μA with integral non-linearity (INL) of 0.45%, and detection of weak signals down to 1.8 microvolt RMS with 92 $\mathrm{nV}/\sqrt{\mathrm{Hz}}$ voltage noise or 0.12 nanoampere RMS with 0.63 $\mathrm{pA}/\sqrt{\mathrm{Hz}}$ current noise. The interaction between Joule heated switching dynamics and the shunt resistor gives rise to stable, voltage-controlled oscillations. In addition, the same device operates as a signal mixer enabling frequency multiplication, illustrating its versatility as a unified platform. By avoiding Josephson junctions the architecture relaxes fabrication constraints while achieving all demonstrated functionality at 3K, providing a compact and tolerant platform for integrated cryogenic electronics.

The rapid development of quantum and cryogenic technologies has created an increasing demand for compact, low noise, and versatile electronic circuit platforms capable of operating efficiently at cryogenic temperatures [1][2][3]. In particular, applications such as superconducting qubits [4], spin qubits [5] and superconducting sensors require high-sensitivity readout, signal amplification, and on-chip processing, all while maintaining minimal thermal load and architectural complexity [6][7][8]. Conventional approaches often rely on systems composed of multiple specialized components [1][9][10], which introduces fabrication challenges, limits scalability, and complicates system integration.

One such specialised component and a central element in many superconducting electronic systems is the Josephson junction [11], which has enabled a wide range of devices including amplifiers, oscillators, and digital logic [12][13][14]. However, Josephson Junction based technologies impose stringent fabrication requirements and can be sensitive to process variations [9][15][16][17], which complicates large-scale implementation. Furthermore, their modelling and design often require nontrivial theoretical frameworks [18][19], limiting accessibility and flexibility in early-stage development. These challenges motivate the exploration of alternative superconducting device concepts that retain high performance while improving fabrication tolerance and architectural simplicity.

In this work, we introduce a superconducting device architecture based on a resistively shunted Heater Nanocryotron (hTron) configuration [9][10][20][21]. The hTron is a thermally coupled superconducting switch, which provides a flexible mechanism for transducing electrical signals through localized heating effects, rather than relying on phase-coherent quantum phenomena [22][23][24]. The device can be seen in Fig.1b. By integrating a shunt resistor into the hTron, not seen in Fig 1b, it enables controlled current redistribution and stable oscillatory operation [10], forming the basis for a multifunctional device platform. Importantly, this approach eliminates the need for Josephson junctions, which significantly relaxes fabrication constraints across a wide range of geometries and material parameters [25][26][27].

Another key advantage of the presented approach is its operational flexibility. Unlike many superconducting devices that require millikelvin environments, the hTron based architecture can operate at elevated cryogenic temperatures on the order of 3 K (this work) or higher depending on the choice of superconductor, as the principle of operation is independent of the choice of superconductor. This significantly lowers the complexity and cost of the required cooling infrastructure, making the technology more accessible and compatible with a broader range of experimental and practical applications. The experiments in this work were performed with the use of external shunts, i.e. outside the cryostat to provide freedom and opportunity for quick adjustments.

Even with these promising features, the design space of the shunted hTron architecture remains largely unexplored. Device performance depends on a range of parameters, including thermal coupling strength, shunt resistance, geometry, and material properties. This provides significant opportunities for optimization, as well as for tailoring device behaviour to specific applications. In this work, we therefore complement experimental demonstrations with simulations that illustrate the breadth of achievable functionality and highlight the available design flexibility.

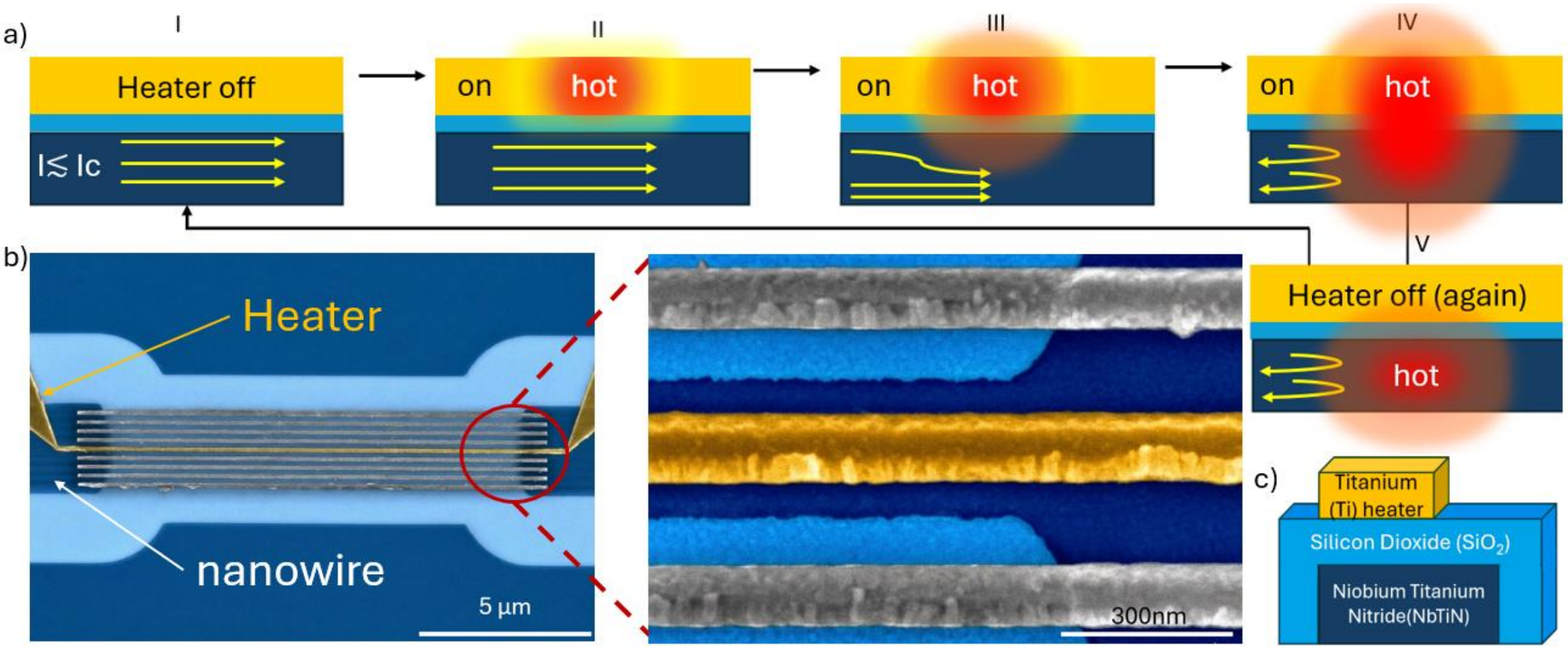

Fig. 1(a) Switching process of the hTron: (I) A superconducting nanowire is biased close to its critical current. (II) Joule heating generated by an adjacent resistive heater raises the local temperature and suppresses superconductivity in the nanowire. (III) As the critical current is reduced, the bias current approaches the new switching threshold. (IV) Once the bias current exceeds the suppressed critical current, the nanowire switches to the normal state. (V) After the heater is turned off, the device cools, superconductivity is restored, and the system resets to its initial state. (b) Colored Scanning Electron Microscope image of the Shunted hTron device, where the grey lines are dummy lines purely for lithographic purposes. (c) Cross section and Color representation of previous images for clarification that the nanowire and heater are dielectrically separated.

Fig 1a schematically explains the principle of operation of the hTron. The process begins with a biased nanowire, with bias current close to the critical current, creating a sensitive state of the superconducting nanowire. Secondly, energy is provided via a current source to the conductive heater, which warms through Joule heating. Thirdly, as the warmed region expands through the dielectric layer, superconductivity is suppressed. Finally, the newly formed normal conducting region starts to expand as current density locally surpasses critical current. This switching mechanism is somewhat analogous to superconducting nanowire single photon detectors (SNSPD’s) [28-35]. To illustrate this single photon detection was performed on our shunted device, as shown in the Supplementary section 3.

In the ideal case, only the energy required to overcome the superconducting gap, often denoted as $2\Delta$, is needed to switch the nanowire, which means that the switching method can be expanded to other mechanisms which can suppress superconductivity such as magnetic field, single phonons or strong electric field [36-39]. In the case of this work a simple conductive wire was used, which through Joule heating caused switching of the nanowire.

The hTron devices, e.g. Fig 1b, were fabricated from a 10 nm NbTiN film deposited by co-sputtering using an AJA Orion system [40][41]. Contact pads were defined by electron beam lithography followed by evaporation of 5 nm Ti - 40 nm Au and lift-off. The NbTiN structures were subsequently patterned with e-beam lithography and etched with reactive-ion $SF_6/O_2$ plasma. To electrically isolate the heater from the superconducting layer, a 40 nm $SiO_2$ dielectric was deposited by ICPCVD using an Oxford Instruments PlasmaPro 100 system. Heater elements were then defined by electron-beam lithography and formed by evaporation of 80 nm Ti. Finally, another lithography, evaporation, and lift-off step was used to deposit 5 nm Ti -160 nm Au on the contact regions.

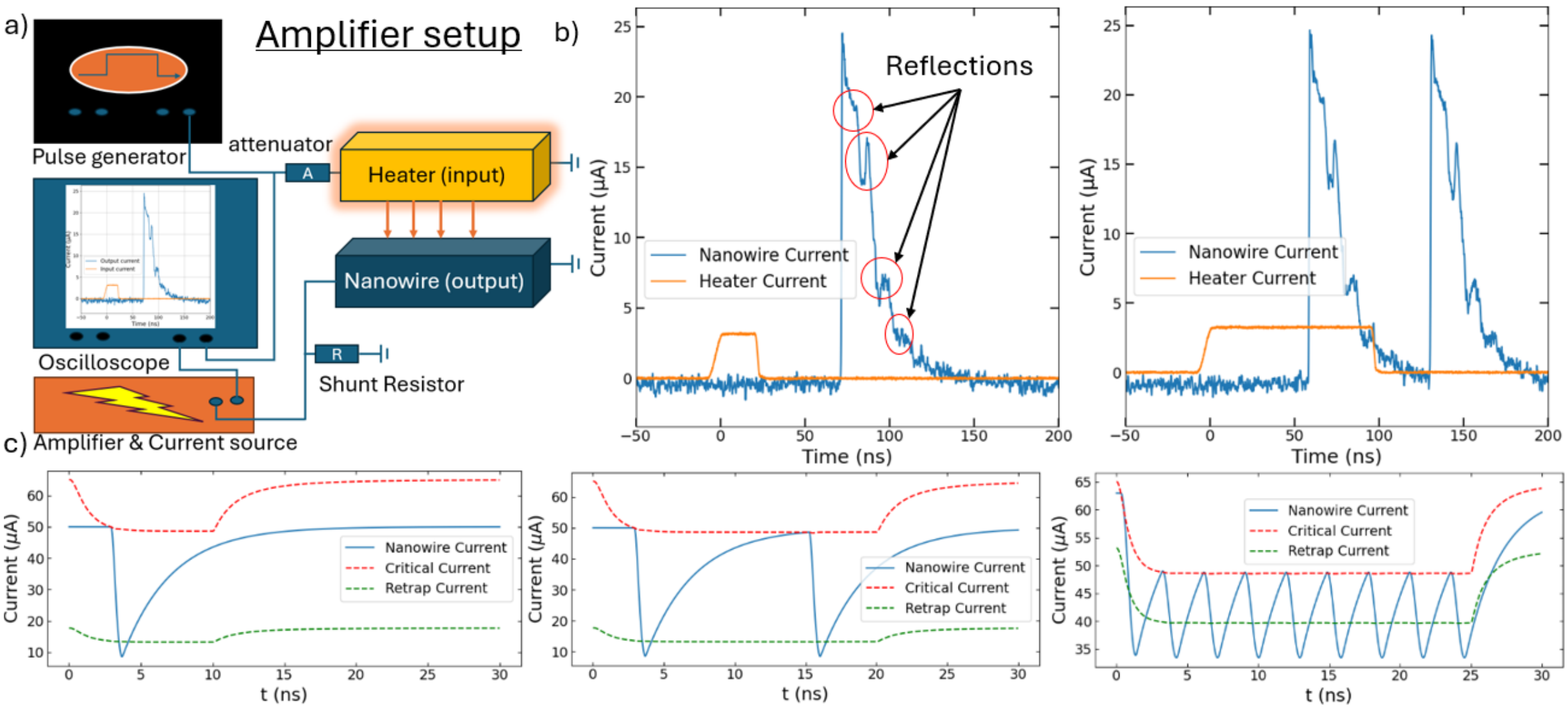

**Fig. 2.** (a) schematic overview of the amplifier setup and wiring. (b) Heater input pulse resulting in corresponding nanowire output pulse and longer heater input pulse corresponding in two nanowire output pulses. (c) underlining theoretical mechanism plot showcasing bias current well below critical current with short and longer pulse length on the first and second frames respectively and on the third frame a significantly higher input bias on the nanowire and the corresponding frequency of nanowire oscillations.

In Fig. 2a the nanowire is biased near critical current. Subsequently, when critical current is surpassed due to the adjacent heater, a voltage pulse is produced and is then amplified by 58 dB for readout (Single Quantum ATLAS SNSPD driver). The heater is biased with a pulse generator (Siglent SDG6052X). Additionally, the nanowire is shunted suing a 50 ohm shunt outside the cryostat. Both the pulse generator and the nanowire source are capacitively coupled to an oscilloscope (Lecroy waverunner 640 zi).

The nanowire bias current must be carefully optimized to balance sensitivity and noise susceptibility. Biasing close to the critical current enhances responsiveness to heater-induced perturbations, enabling efficient signal transduction. However, operation in this regime increases sensitivity to stochastic disturbances, including single-photon events, which can induce spurious switching in superconducting nanowires [28-35] Conversely, lower bias currents improve stability but reduce the device responsivity. In this work, the bias point was selected to provide stable operation while maintaining sufficient sensitivity, with no observable drift or spontaneous switching over measurement intervals exceeding 10 minutes.

Fig. 2b shows the response to a single heater excitation. A voltage pulse applied to the heater induces localized Joule heating, which suppresses superconductivity in the nanowire and drives it into the resistive state, producing a measurable voltage transient. The left panel of Fig. 2b exhibits additional features (highlighted in red) attributed to signal reflections within the circuit. The temporal spacing of these features is consistent with the propagation delay between the nanowire and the shunt resistor, indicating impedance mismatch and partial reflection along the interconnect.

In the right panel of Fig. 2b, a longer duration heater pulse results in the generation of two distinct output pulses. This behaviour arises from the underlying electrothermal dynamics and recovery processes of the nanowire and forms the basis for the extended functionality of the device, including oscillatory and signal processing regimes. The highest amplification, 18,4x, using a single pulse can be found in supplementary section 2.

The circuit is modelled as a shunt resistor in parallel with an hTron inductor series branch. The electrothermal behaviour of the hTron is simulated using the 0D two temperature model found in the publication of Baghdadi et. al. (2020) [10]. The phenomenological electrothermal model describing Joule-heating driven hotspot growth in a switching superconducting nanowire follows Kerman et. al. (2009) [42] and Berggren et. Al. (2020) [10]. The heater and superconducting channel are separated by a dielectric spacer, which provides electrical insulation while enabling coupling through phonon transport. The parameters used in this electrothermal model are derived from experimental and theoretical studies and are discussed in the Supplementary code Material.

Three types of currents are shown in Fig. 2c. critical current, nanowire current and retrapping current. The critical current changes through applied heat. The nanowire current is a parameter of choice set by the driver, however the actual current through the nanowire will change from the chosen value when a switching event occurs. The Retrapping current is a calculated parameter which determines the threshold for the recovery of the superconducting state. When the normal state current falls below the retrapping current, superconductivity is restored. To optimise for faster response, i.e. higher switching frequency, the retrapping current needs to be designed to be close to the critical current, such that the response is faster. In Fig. 2c three distinct states of this system can be observed. From left to right: at nanowire bias far from critical current, a single heater pulse generates a single switching event; at the same bias but longer pulse length, it can be found that a single heater pulse produces exactly two switching events. Alternatively, the same pulse length but with a higher bias can also generate two output pulses; and at higher bias the heater induces periodic resistive pulsing associated with repeated suppression and recovery of superconductivity. For the simulation of the latter material parameters have been adjusted to optimise for a higher oscillation frequency, i.e. the system remains in a stable oscillating regime but exhibits a substantial increase in oscillation frequency. Finally, it should be noted that if the bias current is sufficiently lower than critical current, there are no switching events and bias too close to critical current causes a state in which the system gets stuck in the resistive state due to excessive Joule heating.

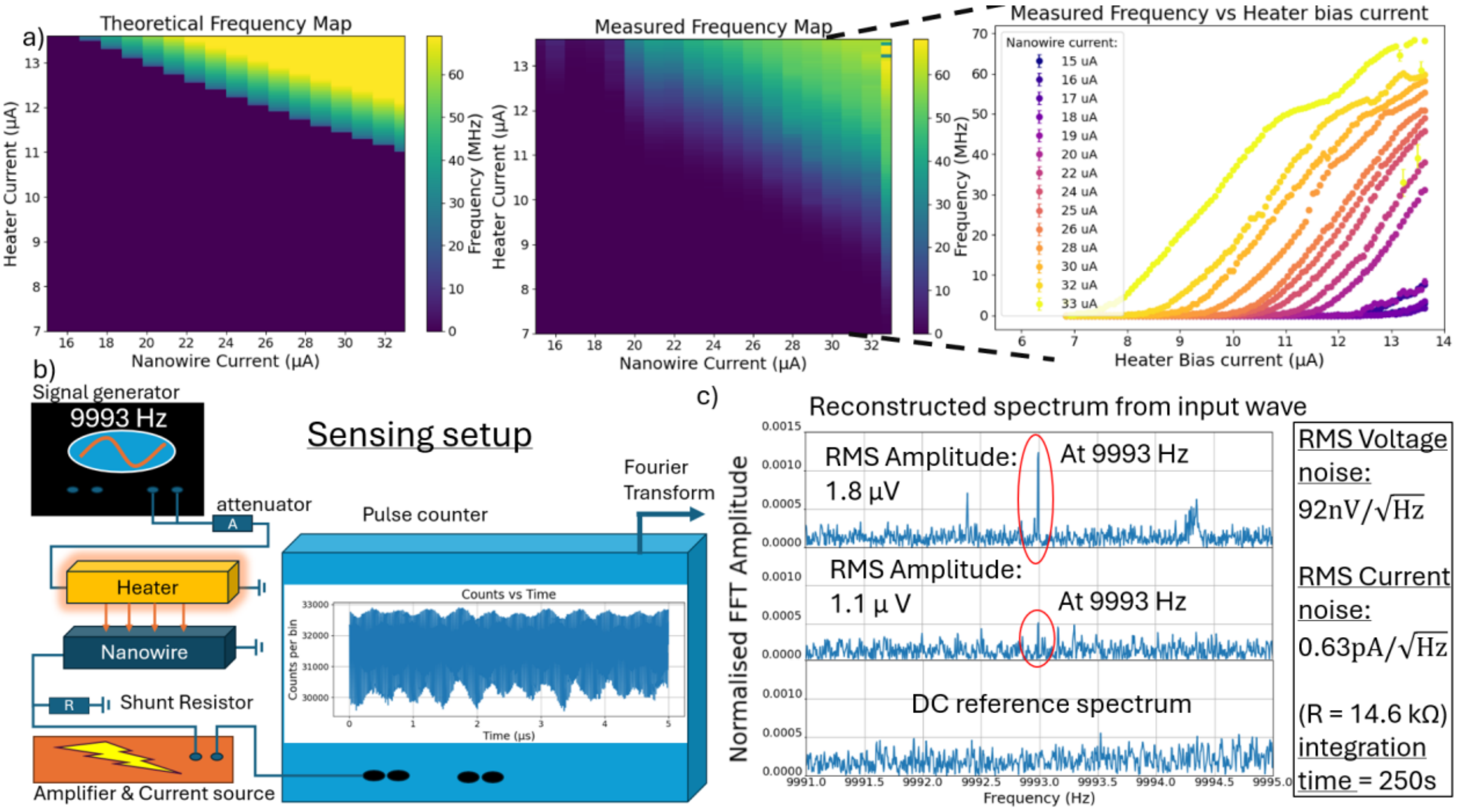

**Fig. 3.** (a) From left to right; theoretical nanowire frequency map with combination of nanowire and heater current contributing to the frequency, with frequency of 0 representing non-oscillating regime, the same but measured frequency map and finally a zoom in on the individual measurements that make up the frequency map to show linear regimes (b) schematic overview of the setup and wiring, starting from a 9993 Hz input signal on the heater and ending in (c) Fourier transform plot of the measured low amplitude 9993 Hz input signal with varying amplitudes and additional details on the right side.

After understanding the origins of nanowire oscillations seen in Fig.2, it is shown in Fig.3 that this behavior can be leveraged to create a sensitive cryogenic, voltage controlled oscillator (VCO). Fig. 3a shows the VCO behavior in more detail. A comparison between the theoretical results and experimental measurements demonstrates qualitative agreement. The model uses fitted thermal boundary conductance, whereas the remaining model parameters are constrained by either direct measurements or values reported in the literature, the details of which can be found in the Supplementary code material. The left panel of Fig.3a contains an analytic/theoretical solution as detailed in the supplementary code material. In the zoomed out region of the measured results on the right side of Fig.3a it can be observed that there are linear stable VCO regimes. The size of these varies depending on the bias current through the nanowire. The optimum sensitivity or VCO gain found in these linear regimes is 19.93 MHz/μA with integral non-linearity (INL) of 0.45%, an overview is presented in the Supplementary section 5.

Frequencies up to 68.2 MHz have been measured, with stable regime frequencies up to around ~65 MHz as can be seen in Fig. 3a. However, if the critical current can be engineered such that it is close to the retrapping current this can improve to 0.52 GHz according to our model. This is achieved by adjusting the Stekly parameter [43], which combines several material properties, as detailed in the supplementary code material. The maximum frequency is ultimately limited by the recovery time of the superconducting nanowire, which sets the characteristic timescale for subsequent switching events[33].

The experimental setup for testing our VCO is schematically presented in Fig.3b and is the same setup as Fig.2a, with the exception of the oscilloscope which is replaced with a Swabian pulse counter. The low amplitude signals were generated with a Siglent SDG6052X and attenuated by -60 dB at room temperature. Added to this is a DC current from the Siglent to bring the system to a constant pulse rate. In Fig. 3c the fast Fourier transform (FFT) of the nanowire output signals have been plotted. As shown in Fig. 3c signals down to 1.1 μV RMS can be measured. This signal significantly improves as we move to 1.8 μV RMS. It is important to note however that the driver is at ambient temperature and only taking into account the noise from the first stage LNA1000 amplifier already results in 0.16 μV

RMS at minimum, as detailed in the Supplementary section 4, implying the possibility for further improvements. Therefore, the current proof of principle demonstrates high sensitivity as a readout system.

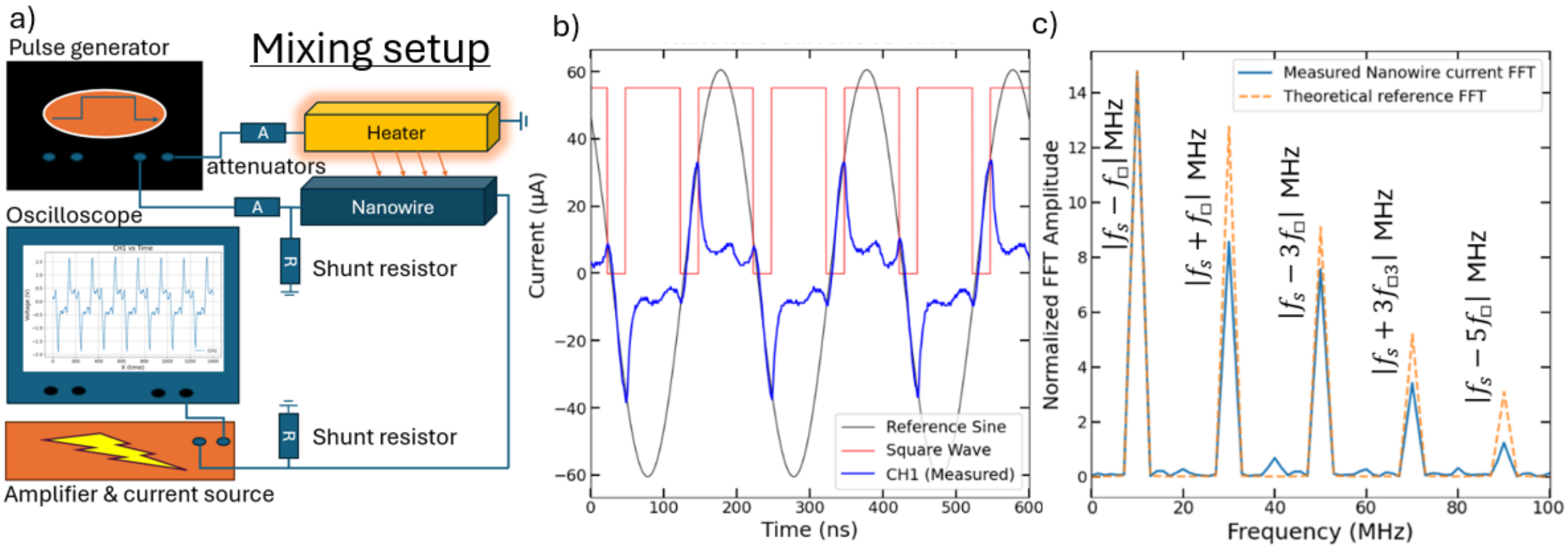

**Fig. 4.** (a) Schematic overview of the frequency mixing setup, fundamental components and wiring. (b) Measured Nanowire output current in blue and sinusoidal input in black and square wave input in red. c) Fourier transform of the multiplication/mixing result in blue with theoretical ideal version, based on the input values, colored orange.

A key property of the nanowire is its ability to undergo controlled switching between the superconducting and resistive states under sufficiently high bias current. This switching behaviour can be exploited for signal mixing, as demonstrated in Fig. 4. This configuration is routed to an amplifier. In contrast to previous measurements, a sinusoidal signal is applied directly to the nanowire, while the heater is driven by a square-wave modulation. The resulting output signal corresponds to a gated version of the input sinusoid, where the heater induced switching modulates the nanowire conductance. To a first order approximation, the device implements a multiplicative operation.

$$V_{\text{out}}(t) = V_{\text{in}}(t) \cdot V_{\text{switch}}(t)$$

with $V_{\text{switch}}(t)$ a periodic switching function, i.e. a square wave, defined by the heater current. This produces mixing products at the sum and difference frequencies, consistent with standard heterodyne operation. Experimentally, the output follows the envelope of the input sinusoid, with deviations from ideal switching visible as residual voltage ripples. The possible frequencies can thus easily be obtained taking into account a square wave function containing odd harmonics.

$$f_{out} = |f_s \pm n_{odd} \cdot f_{\square}|$$

With $f_s$ being the input frequency of the sinewave, $n_{odd}$ being an odd number representing the odd harmonics of the square wave and $f_{\square}$ is the switching frequency of the square wave. This can also be seen in the Fourier Transform of the signal in Fig. 4c.

Beyond conventional mixing, the device can also be interpreted within a delta-sigma ($\Delta\Sigma$) modulation framework. When biased in the oscillatory regime, the nanowire produces a pulse train whose instantaneous switching probability is modulated by the input signal. In the present implementation, this corresponds to a zeroth-order $\Delta\Sigma$-like behaviour, where information is encoded in the density of switching events without explicit feedback or noise shaping. In principle, the architecture could be extended to higher order $\Delta\Sigma$ operation through electrothermal or electrical feedback, enabling noise shaping and improved signal-to-noise ratio through spectral redistribution of quantization noise.

The presented device warrants further investigation due to its potential for ultra-low-energy operation and sensitivity. Assuming ideal transduction, the minimum theoretical energy required to induce a switching event in a superconducting nanowire is on the order of $2\Delta$, corresponding to the energy required to break a Cooper pair. For a typical weak-coupling BCS superconducting gap at ~ Tc = 10 K, this energy is approximately ~1.5 meV ($\sim 2.4 \cdot 10^{-22}$J, or 0.24 zJ) at 3 Kelvin. By comparison, recent work by Wang et al. [44] reported switching energies of 274 aJ, approximately $1.1 \cdot 10^6$ times larger than this fundamental limit. Although practical devices are not expected to achieve ideal transduction [45][46], this comparison highlights the considerable headroom that remains for further improvements in energy efficiency.

Besides energy optimization, speed improvements can also be made assuming a characteristic acoustic phonon velocity of several km/s, the ballistic propagation time across the 40 nm $SiO_2$ barrier [10], is estimated on the order of 10 ps. The delay in the current work can probably be reduced by a higher input pulse, at the cost of amplification factor. Other methods of transduction may be more successful such as magnetic [36], high energy phonon [37], electric field [38], electron ejection [39][47] or photons even [28-35].

The proposed shunted hTron architecture provides a potential pathway toward a unified cryogenic platform for the readout of spin qubit systems by combining signal amplification, readout, and frequency multiplexing within the same superconducting device framework, while remaining compatible with previously demonstrated hTron based control, memory and logic elements [44]. In spin qubit platforms, the signal levels are typically weak and frequency requirements are typically not very high [5][48][49].The shunted hTron enables the transduction of these low frequency, low amplitude signals into easily measurable oscillatory outputs, making it well suited for qubit readout applications, while also providing the logic and memory capabilities in the same architecture for a full cryogenic quantum computing platform.

The frequency conversion inherent to the device operation may also be advantageous for lock-in detection and other phase sensitive measurement techniques. By translating low frequency signals to a higher frequency carrier, measurements can be performed in spectral regions that are less susceptible to low frequency noise sources, including cryogenic thermal fluctuations, drift, and 1/f noise.

Furthermore, hTron based devices have been proposed for superconducting logic and memory functions [45], creating the possibility of performing portions of the required classical processing directly at the cryogenic stage. Such co-integration could reduce wiring complexity, latency, and thermal loading associated with communication between the cryogenic environment and room temperature electronics. Consequently, the shunted hTron may serve as a building block for scalable cryogenic systems in which readout, signal processing, and classical control are realized using a common superconducting technology.

In conclusion, we demonstrated a multifunctional superconducting device based on a shunted hTron architecture, enabling amplification, voltage controlled oscillations, sensitive signal readout, and signal mixing within a single platform. By introducing a resistive shunt, stable and tuneable electrothermal dynamics are achieved, resulting in current gain, tuneable oscillatory regimes, and detection of weak signals. The simple device architecture facilitates fabrication and improves tolerance to design variations, while maintaining robust operation at temperatures around 3 K. The ability to detect low amplitude signals and perform basic signal processing highlights the versatility of the platform for cryogenic electronics. Further optimization of device geometry, thermal coupling, and on-chip integration is expected to improve speed, energy efficiency, and scalability, opening pathways toward in-situ signal processing and computation in emerging quantum technologies.

# Author declarations

## Conflicts of interest

Iman Esmaeil Zadeh and Mischa Mykhailov are employees of Single Quantum and may profit financially. The authors have no conflicts to disclose.

# Acknowledgements

The authors would like to thank the Kavli Foundation for its support through the Kavli Institute Innovation Award (KIIA) (LS-2023-GR-14-2778).

# Data availability

The data that support the findings of this study are available from the corresponding author upon reasonable request.